\documentclass[iicol,pdflatex]{sn-jnl}
\usepackage{graphicx}%
\usepackage{multirow}%
\usepackage{amsmath,amssymb,amsfonts}%
\usepackage{amsthm}%
\usepackage{mathrsfs}%
\usepackage[title]{appendix}%
\usepackage{xcolor}%
\usepackage{textcomp}%
\usepackage{manyfoot}%
\usepackage{booktabs}%
\usepackage{algorithm}%
\usepackage{algorithmicx}%
\usepackage{algpseudocode}%
\usepackage{listings}%
\usepackage{booktabs}
\usepackage{siunitx}

\title{First continuous-wave superconducting accelerator-based X-ray free-electron laser}
\author*[1]{Y. Ding}\email{ding@slac.stanford.edu}
\author[1]{S. Aderhold}
\author[1]{G. Adhikari}
\author[1]{C. Adolphsen}
\author[1]{L. Alsberg}
\author[1]{A. Benwell}
\author[1]{T. Beukers}
\author[1]{D. Bohler}
\author[1]{A. Brachmann}
\author[1]{D. Cesar}
\author[1]{W. Colocho}
\author[1]{J. Cryan}
\author[1]{G. Dakovski}
\author[1]{F.-J. Decker}
\author[1]{D. Dowell}
\author[1]{A. Edelen}
\author[1]{M. Ehrlichman}
\author[1]{A. S. Fisher}
\author[1]{E. Fauve}
\author[1]{D. Gonnella}
\author[1]{P. Heimann}
\author[1]{S. Hoobler}
\author[1]{X. Huang}
\author[1]{Z. Huang}
\author[1]{B. Jacobson}
\author[1]{G. Just}
\author[1]{T. Kabana}
\author[1]{P. Krejcik}
\author[1]{A. Lutman}
\author[1]{D. Magana}
\author[1]{A. Marinelli}
\author[1]{C. B. Mattison}
\author[1]{T. Maxwell}
\author[1]{J. May}
\author[1]{J. Mock}
\author[1]{S. Moeller}
\author[1]{J. Morgan}
\author[1]{J. Nelson}
\author[1]{N. Neveu}
\author[1]{H.-D. Nuhn}
\author[1]{A. Osman}
\author[1]{R. Porter}
\author[2]{J. Qiang}
\author[1]{T. Raubenheimer}
\author[1]{V. Ravindranath}
\author[1]{R. Roussel}
\author[1]{M. Seaberg}
\author[1]{W. Schlotter}
\author[1]{S. Shrishrimal}
\author[1]{T. Smith}
\author[1]{N. Sudar}
\author[1]{Y. Sun}
\author[1]{J. Tang}
\author[1]{T. Vecchione}
\author[1]{M. Woodley}
\author[1]{L. Zacarias}
\author[1]{Z. Zhang}
\author[1]{F. Zhou}
\author[1]{D. Zhu}
\author[1]{Z. Zhu}
\author[1]{C. Zimmer}
\affil[1]{SLAC National Accelerator Laboratory, 2575 Sand Hill Road, Menlo Park, CA 94025, USA}
\affil[2]{Lawrence Berkeley National Laboratory, 1 Cyclotron Road
Berkeley, CA 94720, USA}

\date{\today}

\begin{document}

\abstract{The first continuous-wave superconducting accelerator-based X-ray free-electron laser has been commissioned at the SLAC National Accelerator Laboratory, with evenly spaced pulses at 100\% accelerator duty cycle. First lasing was achieved in the summer of 2023 at 1~kHz, with pulse rate and performance steadily ramping up in the following years. In 2025, bunch rates up to 93~kHz were demonstrated, and up to 71~kHz of soft X-ray pulses were delivered to experimental stations, producing average X-ray power up to 20~W. We report the electron beam and X-ray free-electron laser commissioning performance with the continuous-wave superconducting accelerator. An exceptional linac electron beam energy stability (\textless~$5\times 10^{-5}$ at 3.75~GeV) at high repetition rate has been routinely achieved, enabling stable X-ray photon energies for user experiments.   }
\maketitle

\section*{Introduction}

Since the operation of the first hard X-ray free-electron laser (XFEL) at the Linac Coherence Light Source (LCLS) in 2009~\cite{LCLS_2010}, excitement in the science enabled by the unique sources has led to the investment in and construction of several new XFEL sources worldwide~\cite{ishikawa2012sacla, allaria2012highly, zhao2012eehg, kang2017palxfel, prat2020swissfel, decking2020mhz}. Early XFEL facilities were based on normal-conducting~(NC) linear accelerator~(linac) technology powered by pulsed radio-frequency~(RF) fields. This pulsed RF mode, in which RF power is delivered in short high-power bursts, minimizes the average heat load in the accelerator cavities, but also limits the repetition rate to approximately 100 Hz~\cite{LCLS_2010, ishikawa2012sacla, allaria2012highly, zhao2012eehg, kang2017palxfel, prat2020swissfel}. Nevertheless, these low-rate XFELs have achieved unprecedented peak brightness and revolutionized ultrafast science by delivering laser-like, highly-coherent femtosecond- to attosecond-long X-ray pulses with nanometer to angstrom spatial resolution~\cite{bostedt2016lclsfirstfive}. 

The path toward higher repetition-rate XFELs was paved by the adoption of superconducting~(SC) RF technology. This approach was implemented at the FLASH facility at DESY, which began operation in 2005 as the world's first superconducting linac-based short-wavelength FEL from the extreme ultraviolet to the water window, initially delivering up to 700~pulses per second~\cite{ackermann2007operation}. Building on this success, European XFEL (EuXFEL) extended this technology to the hard X-ray domain. Commissioned in 2017, its superconducting linac adopts a macro-pulsed burst operating mode, delivering up to 2,700 pulses per burst, repeated at 10~Hz~\cite{decking2020mhz}. This macro-pulsed burst mode, uniquely enabled by superconducting RF technology, increases the effective beam rate per second by more than two orders of magnitude compared to normal-conducting XFELs. 

In this paper, we present the commissioning and operational performance of the LCLS-SC facility, the world's first XFEL driven by a continuous-wave (CW) superconducting linac as part of the LCLS-II project~\cite{galayda:ipac18-moygb2}. In this linac, the RF accelerating fields remain on continuously, enabling accelerator operation at a duty cycle of 100\%. CW operation eliminates the macro-pulsed bursting structure, allowing the electron beam to be distributed into a uniform, continuous train of pulses. In late 2025, an operating pulse rate of  93~kHz was achieved, with a full design rate of 929~kHz planned as safety systems are certified for higher power operation. At full rate, the facility could ultimately deliver over 8,000 times more X-ray pulses per second than its predecessor, the NC-linac-based LCLS (now LCLS-NC), while also offering exceptional stability and flexibility for user experiments. CW operation opens a new frontier for XFEL science, enabling low cross-section X-ray measurements, such as resonant inelastic X-ray scattering in quantum materials and ultrafast studies of photochemical and photocatalytic processes under realistic conditions~\cite{LCLS-II-Science}.

\begin{figure}
\centering
\includegraphics[width=0.98\linewidth]{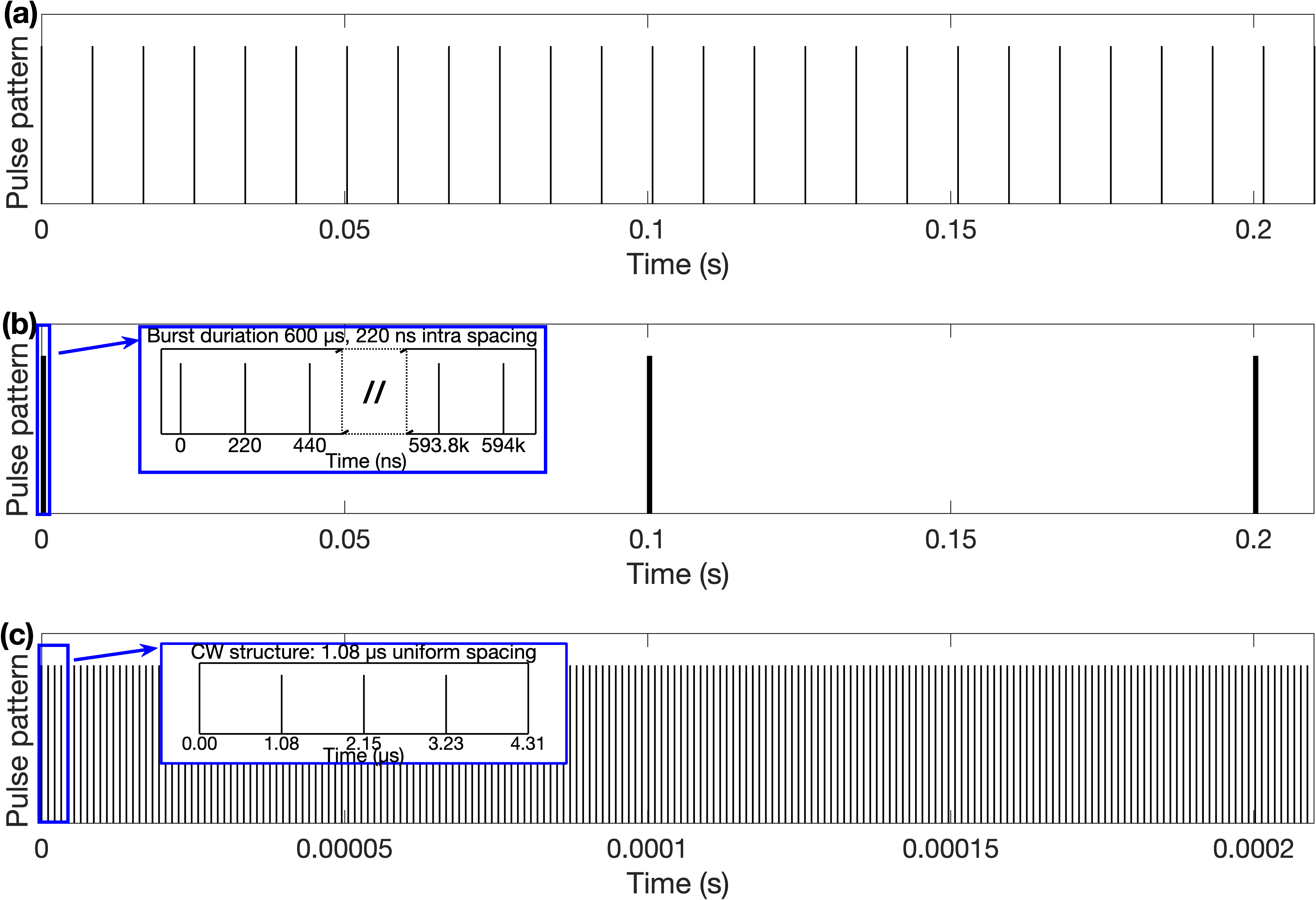}
\caption{ XFEL beam timing pattern evolution from low rate to macro-pulsed bursts and continuous operation. (a) The timing pattern of the normal-conducting accelerator at LCLS-NC with 120-Hz beam rate. (b) The macro-pulsed burst-mode timing pattern at the EuXFEL, with 10~Hz burst consisting of up to 2700 pulses in each burst. (c) The uniform, continuous timing pattern at 929 kHz at LCLS-SC. Also note for the CW mode, the plotted time range is 0.22~ms, which is 0.1\% of the time range shown in the other two plots (0.22~s).}
\label{Fig1:timing_pattern}
\end{figure}

Figure~\ref{Fig1:timing_pattern} illustrates the evolution of the X-ray FEL timing structure through three distinct operational regimes. At the top, LCLS-NC represents the normal-conducting approach: its beam rate is determined by the rate of microsecond RF pulses that power normal-conducting accelerator cavities. The successful operation of LCLS-NC as the first hard X-ray FEL was instrumental in benchmarking XFEL theory and validating key undulator and X-ray instrumentation technologies, laying the foundation for further accelerator and FEL physics development~\cite{huang07k, pellegrini2016physics}. The middle and bottom rows show examples from EuXFEL and LCLS-SC; both are based on superconducting accelerators. The sub-millisecond-long RF macro-pulses used at EuXFEL are approximately three orders of magnitude longer than those of normal-conducting accelerators, improving the RF duty cycle from the $10^{-4}$ scale for normal-conducting accelerators to $\sim$1\%. The LCLS-SC with a 100\% RF duty cycle supports a continuous, uniformly distributed train of X-ray pulses at rates up to 929~kHz, or a mixture of lower rates and bursts. While CW operation offers transformative advantages, it also brings challenges in meeting the very fast computational time requirements in many subsystem electronics and handling continuous high beam power.

\section*{Results}
\subsection*{Electron source}
\begin{figure*}
    \centering
    \includegraphics[width=0.95\linewidth]{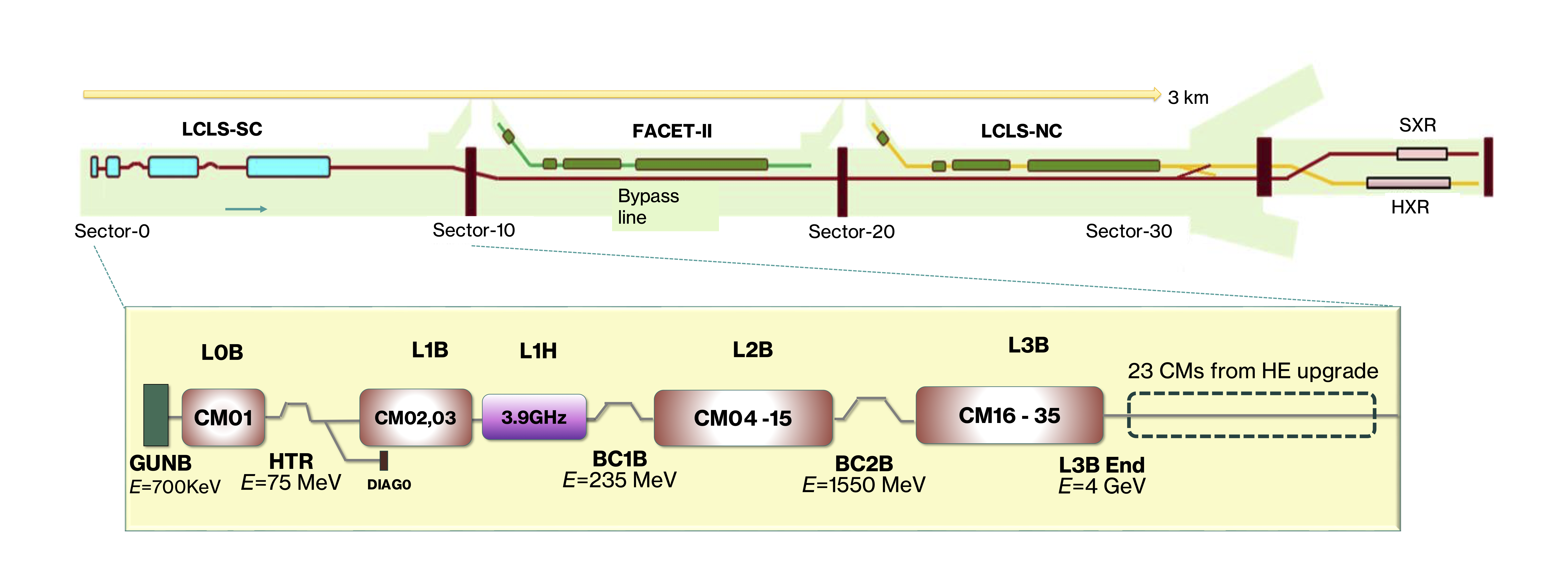}
    \caption{Schematic layout of the SLAC 3-km-long accelerator tunnel that houses LCLS-SC, FACET-II and LCLS-NC, and downstream transport and undulator lines. The LCLS-II project replaced the normal-conducting linac in the first third of the tunnel with a superconducting linac (cryomodules CM01 to CM35). Currently, 23 additional 1.3~GHz cryomodules are being installed by the high-energy (HE) upgrade project to increase the nominal linac beam energy from 4~GeV to 8~GeV. }
    \label{Fig2:LCLS2_layout}
\end{figure*}

The general layout of the LCLS-SC facility is shown in Fig.~\ref{Fig2:LCLS2_layout}. The core subsystems include an electron source, a superconducting linac, two bunch compressors, a post-linac transport line, a bunch kicker (spreader) system, two undulator lines (for hard and soft X-rays), and the X-ray transport lines and experimental stations. 

The electron source, also called an injector, is designed to generate uniformly distributed MHz-rate, low-emittance electron bunches with continuous-wave RF operation. This is achieved using a normal-conducting very-high-frequency (VHF) RF gun operating at $185.7$~MHz, which was designed and built by Berkeley Lab following their decade-long advanced photoinjector experiment (APEX) program~\cite{PhysRevSTAB.15.103501}. A substantial heat load from the continuous RF power was carefully considered in the design, and two buncher cavities were adopted for velocity bunching (See Methods). 

Injector commissioning included two phases. First, the normal-conducting subsystems were commissioned from 2018 to 2020, including the photocathode-plug load-lock system, IR to UV laser system, RF gun and buncher cavities and tuners, beam diagnostics, magnets and controls~\cite{PhysRevAccelBeams.24.073401}. After the first cryomodule (CM01 in Fig.~\ref{Fig2:LCLS2_layout}) became operational in 2022, the full injector system was commissioned up to 90~MeV. During this process, modifications were implemented to achieve low-emittance beams with reduced dark currents and beam halos, while maintaining low field emissions in CM01 (see Methods). A dedicated diagnostic line (DIAG0 in Fig.~\ref{Fig2:LCLS2_layout}) downstream of the laser heater (HTR in Fig.~\ref{Fig2:LCLS2_layout}), interleaved with high-rate operation, allows extraction of beam samples at up to 120~Hz to measure emittance and bunch length~\cite{roussel2026autonomousoperationdiag0diagnostic}. With 75~pC bunches, transverse normalized emittances as low as 0.5~mm-mrad have been measured, consistent with expectations as discussed in Ref.~\cite{Zhou_2026_injector}.  

\subsection*{Electron beam acceleration}
The superconducting linac includes 35 standard cryomodules with a total of 280 nine-cell, 1.3-GHz niobium cavities, and two harmonic cryomodules with a total of 16 nine-cell, 3.9-GHz niobium cavities, which were built by Fermilab and Jefferson Lab~\cite{peterson:srf15-thpb119}. As shown in Fig.~\ref{Fig2:LCLS2_layout}, the linac consists of three sections (L1B+L1H, L2B, and L3B) separated by two four-dipole bunch compressors (BC1B and BC2B), totaling about 700~m. The superconducting cavities operate at 2.0~K ($-271.15^{\circ}\text{C}$), enabled by a 4-kW (at 2.0~K) cryoplant~\cite{cryoplant}. The  linac was designed to operate in continuous-wave mode at a 100\% duty cycle. CW operation places stringent demands on power source efficiency and stability, as well as on the management of cryomodule heat load (see Methods).

The superconducting linac was first cooled down to 2.0~K in April 2022~\cite{Shrishrimal_2025}. Linac commissioning began with the pre-beam characterization of the SRF cavities at 2.0~K, including measurements of their gradient limitations, quality factors, and field emission~\cite{ZacariasSRF23Q0, CravattaSRF23multipacting}. RF measurements confirmed that cavity performance was well preserved after transport and installation~\cite{AlsbergSRF25}. Next, with the electron beam, the RF phase of each cavity was scanned to define its zero phase to be the on-crest accelerating phase. Once all cavity phases were properly calibrated, electron bunches were accelerated at the desired phases to achieve the target energy and longitudinal compression. 

The SC linac typically operated at a final beam energy of 3.75~GeV, and with 75-pC bunches, which are compressed to produce a peak current of $\sim$1~kA after BC2B, approximately 100 times higher than in the injector. Reaching an energy of 4.3 GeV after L3B has been planned for the high energy upgrade (See Methods). 

\subsection*{X-ray generation}

Downstream of the SC linac, the beams are transported through a 2-km bypass line, near the ceiling of the linac tunnel, to the beam spreader area. The spreader system incorporating two sets of magnetic kickers~\cite{LCLS-II-kicker} can direct each electron bunch to one of the two parallel $\sim$700-m-long beamlines, each connecting to a $\sim$100-m-long undulator line followed by an electron beam dump. A third, straight-ahead beamline leads to a dump where non-kicked bunches can be diagnosed. Each of the three beam dumps is rated for 120~kW of continuous electron beam power.

The undulator system has been upgraded from the original LCLS design and now consists of two parallel beamlines: a soft X-ray (SXR) line with vertical-gap undulators producing horizontally polarized light and a hard X-ray (HXR) line with horizontal-gap undulators producing vertically polarized light. The undulator segments were built by Argonne and Berkeley Lab~\cite{PhysRevAccelBeams.20.010701, leitner:ipac17-tupab123}, and both beamlines consist of variable-gap undulators allowing for flexible tuning of the X-ray photon energy at a fixed linac energy~\cite{montironi:icalepcs19-wecpl03}. The vertical polarization of the HXR FEL is unique to LCLS, making it ideal for scattering experiments conducted in the horizontal plane. Both beamlines are also designed to accept electron beams from either the new superconducting linac or the original LCLS normal-conducting linac. With this layout, the two undulator systems were first commissioned using the well-established 120~Hz normal-conducting linac beam and served users beginning in summer 2020, prior to superconducting linac operation.

The FEL amplification process develops from shot noise in the electron bunch along the undulator, a mode called self-amplified spontaneous emission (SASE)~\cite{kondratenko80s, bonifacio84pn}. Typical SASE FEL commissioning and tuning with the superconducting-linac beam follows a procedure in which a very low current electron beam is first directed to a tune-up dump located just upstream of the undulator line. Once the beam is optimized, it is sent through the undulator, initially in a single-shot mode and then at low repetition rates. 

First lasing at a pulse rate of 1~kHz was achieved in August 2023 in the SXR line, followed by lasing in the HXR line at 1~kHz two weeks later~\cite{Rini2023}. Subsequently, extensive commissioning of the beam quality and safety system was performed along with increasing the operational beam rate and power. In parallel, commissioning of the X-ray beamlines and experimental instrumentation proceeded. 

\subsection*{ X-ray and lasing diagnostics}
There are two separate beamlines for X-ray transport and diagnostics, one for each of the undulator systems. Beam imagers are used at low rates to capture the initial lasing and X-ray distributions. At high rate, the pulse energy is characterized with gas monitor detectors in the SXR line~\cite{Moeller:ig5027}, and with a power meter in the HXR line~\cite{Heimann2018}. More details on X-ray characterization are reported in ref.~\cite{Heimann_2025}. 

Since the FEL lasing process leads to energy loss in the electron bunch, measuring the total energy loss with beam position monitors has also been used to characterize the X-ray pulse energy~\cite{LCLS_2010}. A more comprehensive approach is to measure the FEL induced time-dependent energy loss and energy spread growth along the electron bunch. This time-resolved measurement employs normal-conducting X-band transverse deflecting cavities (XTCAVs)~\cite{PhysRevSTAB.17.102801}, whose timing systems were upgraded to be compatible with both normal-conducting and superconducting linac operation. 

\begin{figure}[h]
    \centering
    \includegraphics[width=0.98\linewidth]{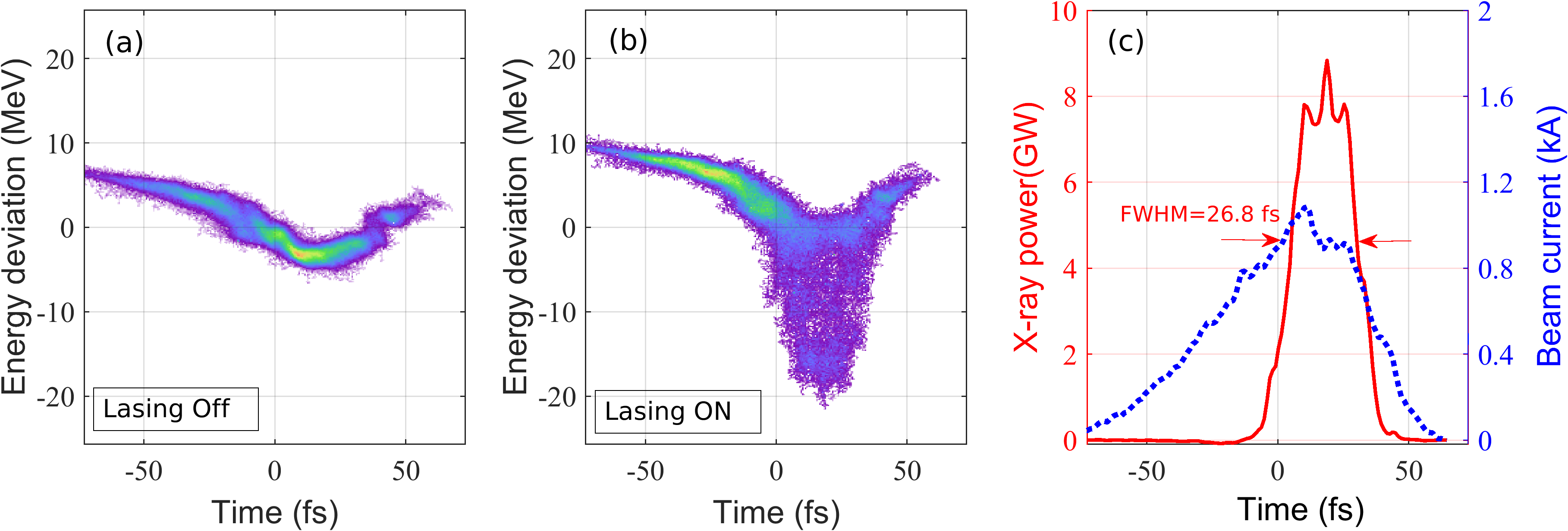}
    \caption{Examples of XTCAV measurements for lasing detection and X-ray profile reconstruction. (a): electron beam longitudinal phase space with lasing suppressed; (b): regular lasing conditions; (c) reconstructed X-ray power profile from the energy spread growth due to lasing effects. The bunch current profile with peak current about 1~kA is also shown in (c). In this example, the electron beam energy was 3.5~GeV, and the X-ray photon energy was 400~eV. }
    \label{fig:TREX}
\end{figure}

Figure~\ref{fig:TREX} shows the lasing effect on an electron bunch's longitudinal phase space, as measured with the XTCAV in the SXR line. Compared with the lasing-suppressed image, one can directly observe the lasing ``footprint" in the ``lasing-on" image. Following the established procedure~\cite{Behrens2014}, the X-ray power profile was reconstructed by analyzing the time-resolved energy loss or the growth in the energy spread.   

\subsection*{High power operation}
High-power operation requires strict control of beam power and minimization of beam loss. Machine protection~\cite{Mock_MPS_2023} and beam containment systems~\cite{clarke:fls18-thp1wd02}, such as the average current and beam loss monitors~\cite{ludlow:napac22-mopa30, fisher:ibic23}, are first calibrated at low repetition rates and with a burst of bunch trains. These systems are then interlocked to ensure that beam power and beam losses remain within safe limits throughout the accelerator and beamline. 

Key strategies have been developed to minimize beam loss during high power operation. The procedures include injector optimization and halo suppression~\cite{zhang2025beamhaloformationlongitudinaltransverse}, orbit steering, collimator optimization, transverse phase-space matching, bunch compression optimization, and dispersion correction. Together with successful suppression of dark current in the injector (see Methods), beam losses at high rates can be maintained below requirements. From past observations, we anticipate losses below 20~W in most locations at all achieved operating beam powers, with levels below 100~mW in the two undulator lines, but accurate values await a full calibration of the beam-loss monitoring system during the restart period after the high-energy upgrade~\cite{raubenheimer:fls18-mop1wa02}. 

By May 2024, operation at 8~kHz was achieved in the SXR line, marking the official start of the soft X-ray experimental program. Subsequently, ramping up the SXR beam rate for users steadily progressed to 16~kHz, 33~kHz, and 71~kHz, including a successful machine demonstration of reaching 93~kHz in late 2025. Before 2026 downtime, the electron beam power reached 20~kW and the maximum average X-ray power was measured at $\sim$20~W (at 390~eV). In Table~\ref{tab:parameters}, the key performance parameters and the operational values achieved in 2025 are listed.

\begin{table*}[h]
\centering
\caption{Key performance parameters at the LCLS-SC facility.}
\label{tab:parameters}
\begin{tabular}{@{}llcc@{}}
\toprule
\textbf{Parameter} & \textbf{Unit} & \textbf{Design} & \textbf{Achieved in 2025} \\
\midrule
Energy range & GeV & 2.5--4 & 3.75 \\
Nominal bunch charge & pC & 20--300 & 50, 75 \\
Beam repetition rate & kHz & 929 & 92.9 \\
Peak bunch current & kA & 0.6--1.2 & $\sim$1 \\
Final bunch length (r.m.s.) & fs & 15--100 & $\sim$30 \\
Injector emittance at 75~pC& mm-mrad & 0.4 & 0.5--0.7 \\
SXR Undulator active length & m & 71 & 71 \\
SXR Period length, $\lambda$ & mm & 39 & 39 \\
SXR maximum $K$ & & 5.48 & 5.68 \\
SXR photon energy &eV & 200--1300 & 200--1300 \\
HXR Undulator active length & m & 109 & 109 \\
HXR Period length, $\lambda$ & mm & 26 & 26 \\
HXR maximum $K$ & & 2.44 & 2.58 \\
HXR photon energy &eV & 1000--5000 & 1000--3500 \\
Max. Electron beam power & kW & 120 & $\sim$20 \\
Max. X-ray power & W & 200 & $\sim$20 \\
\bottomrule
\end{tabular}
\end{table*}

\subsection*{SXR FEL pulse energy versus photon energy}
\begin{figure}
    \centering
    \includegraphics[width=0.98\linewidth]{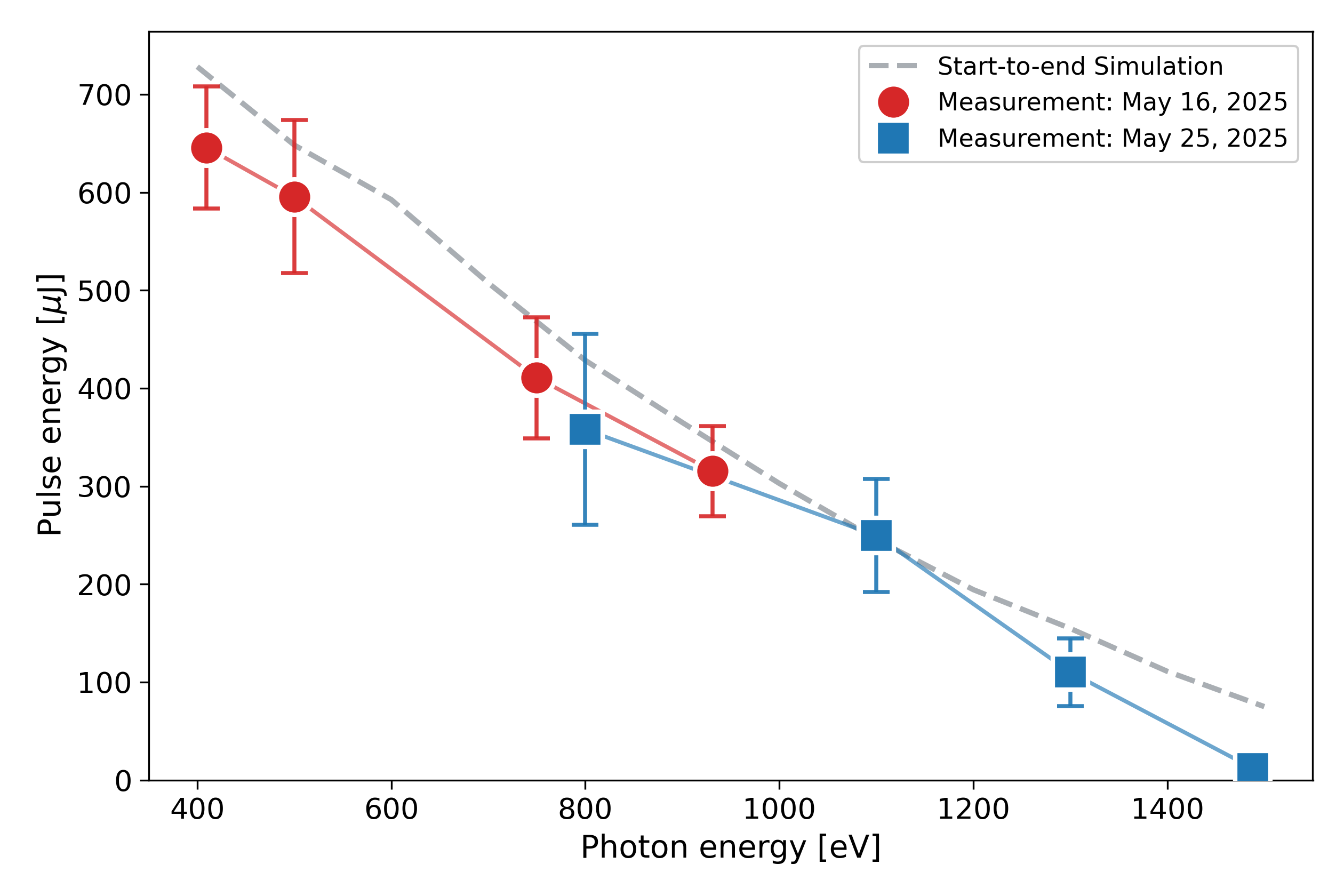}
    \caption{SXR FEL pulse energy measured with gas monitor detector vs photon energy with bunch charges of 75~pC at 3.75~GeV, and beam rate of 33~kHz. The data were measured over two shifts by changing the undulator gap to achieve different photon energies. The error bars represent 1-$\sigma$ rms deviation during the tuning period on the shift. See the text for details of the start-to-end simulations. }
    \label{fig:FEL_vs_phE}
\end{figure}

Since May 2024, the high-repetition-rate FEL science program has used the soft X-ray undulator line while the hard X-ray undulator line supported users with 120-Hz beam from the normal-conducting linac. In Fig.~\ref{fig:FEL_vs_phE}, we plot the measured FEL pulse energy in the expected soft X-ray operating range. These measurements were recorded during two shifts in May 2025 with bunch charges of 75~pC at 33~kHz. 

A start-to-end simulation was performed to benchmark the measured FEL performance. The simulation started with the injector beam using Astra~\cite{astra}, then continued with tracking through the linac and transport lines using Elegant~\cite{borland00}. The FEL simulations were performed with Genesis 1.3~\cite{REICHE1999243}. The IMPACT code suite~\cite{PhysRevSTAB.9.044204, QIANG2000434} was also used with a high fidelity number of particles for general benchmarking with Astra and Elegant results. The injector output beam from the simulations was scaled to match the measured projected emittance of 0.7 mm-mrad while the slice energy spread was treated as a variable. A good match with the data was achieved when the simulated slice energy spread at peak lasing was 1.8 MeV and the current was about 1 kA. This energy spread value is higher than estimations from XTCAV measurements ($\textless$1.4~MeV); one explanation is that there are other effects degrading the FEL performance in the real machine but not included in the simulations, such as dispersion leakage, high-order optical effects from magnet misalignment, and imperfect beam matching. A larger energy spread was adopted to account for these effects in the simulations.

\subsection*{Electron and X-ray beam stability}

Stable beam energy is a defining characteristic of a CW superconducting accelerator. During operation, the uncorrelated phase and amplitude variations of individual cavities are continuously monitored, with short-term ($\sim$1~s) phase errors in the 0.01 to 0.02~deg range and amplitude errors of about 0.01\%, which are basically consistent with the low-level RF (LLRF) regulations~\cite{doolittle:srf17-frxba02} and much better than required~\cite{emma:fel14-thp025}.

For longer-term energy and FEL stability, the average bunch charge from the injector and the beam energy at various points along the linac are regulated with feedback loops on the few-second time scale. This mitigates slow variations in the beam current from injector laser power, changes in the cathode quantum efficiency, and systematic phase drifts in the linac driven by the linac gallery temperature variations. 

\begin{figure}
    \centering
    \includegraphics[width=0.98\linewidth]{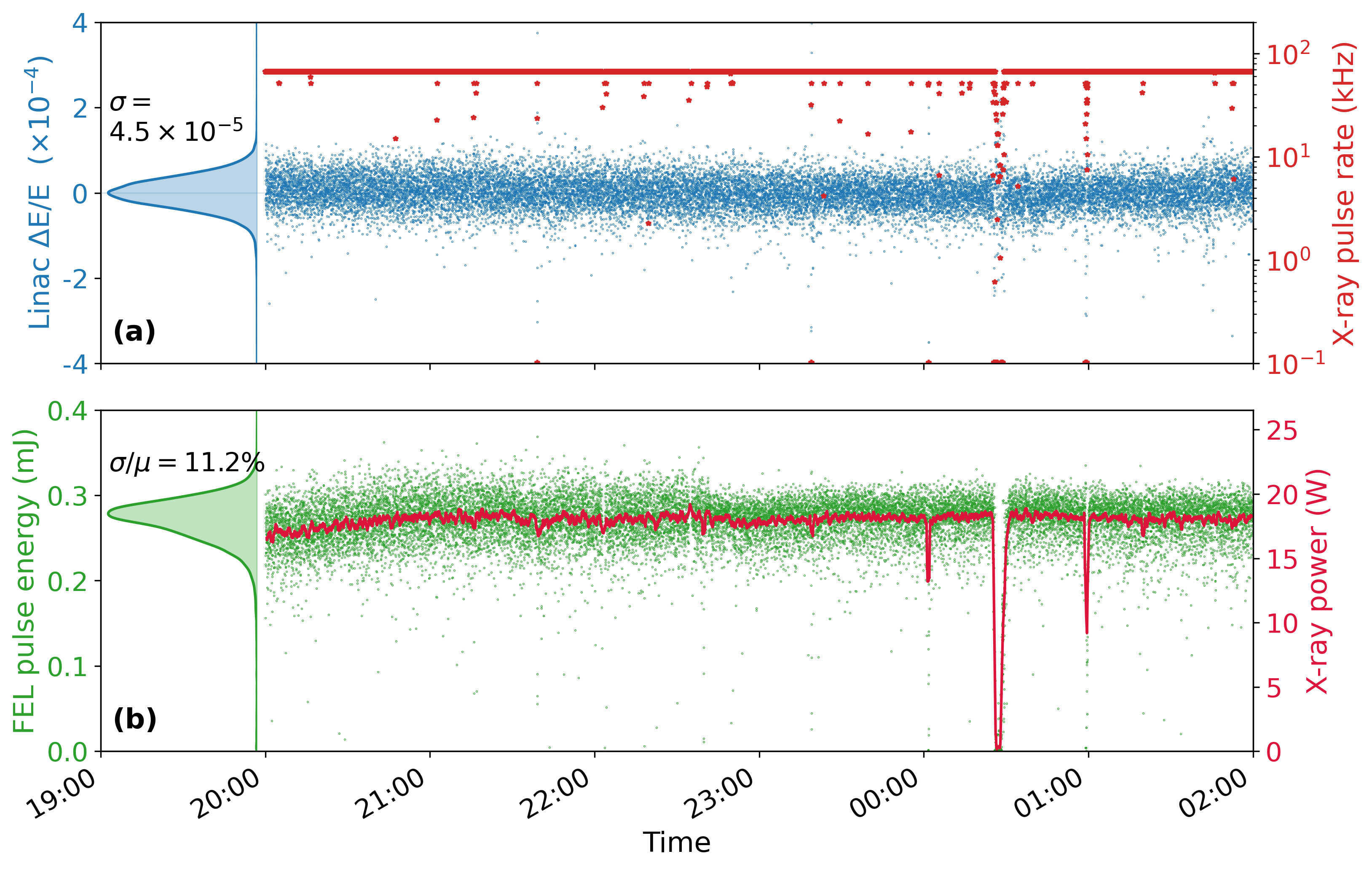}
    \caption{Data showing the beam and FEL pulse energy stability over 6 hours when operating at 66~kHz~(data sampled at 1~Hz, recorded from 12/11/2025 20:00). (a): the electron beam relative energy measured with beam position monitors in a dispersive area just downstream of the linac, and the X-ray rates. (b): The  X-ray pulse energy measured with a gas monitor detector, and the calculated X-ray average power in red curve. The photon energy was changed at 22:40 from 440~eV to 380~eV. Slow beam-based feedback systems were active during this period. }
    \label{fig:FELjitter6h}
\end{figure}

Figure~\ref{fig:FELjitter6h} shows an example of the long-term stability of the electron beam and X-ray pulse energy over 6 hours of continuous operation at a beam repetition rate of 66~kHz. Data were acquired at 1~Hz throughout a user shift when minimum machine tuning was applied. With the slow beam-based feedback systems active, the r.m.s. energy deviation measured at the end of the linac was $4.5 \times 10^{-5}$ (at 3.75~GeV) over 6 hours with no observable linear drift. For comparison, the design specification for energy jitter is $1 \times 10^{-4}$ at 4~GeV in the LCLS-SC linac~\cite{emma:fel14-thp025}; the typical energy jitter in the LCLS-NC linac is $\sim$$4 \times 10^{-4}$ at 14~GeV~\cite{f.-j:ipac14-thpro035}, and the EuXFEL SC linac reports $\sim$$1 \times 10^{-4}$ at $\sim$14~GeV~\cite{{decking2020mhz}}. Figure~\ref{fig:FELjitter6h} also shows the SXR FEL pulse energy r.m.s. jitter was 11.2\%, which was primarily from SASE noise fluctuations  combined with fast variations in charge, current, and energy. The calculated X-ray average power is also plotted for this period, showing about 18~W. During this period, the machine operated steadily at 66~kHz with occasional brief drops to 51~kHz or lower. These events were typically triggered by intermittent beam loss or charge fluctuations, prompting the machine protection system to momentarily reduce the rate before rapid recovery. One notable event in the dataset shows a more significant rate drop that required approximately 10 minutes for full recovery.

\begin{figure}
    \centering
    \includegraphics[width=0.98\linewidth]{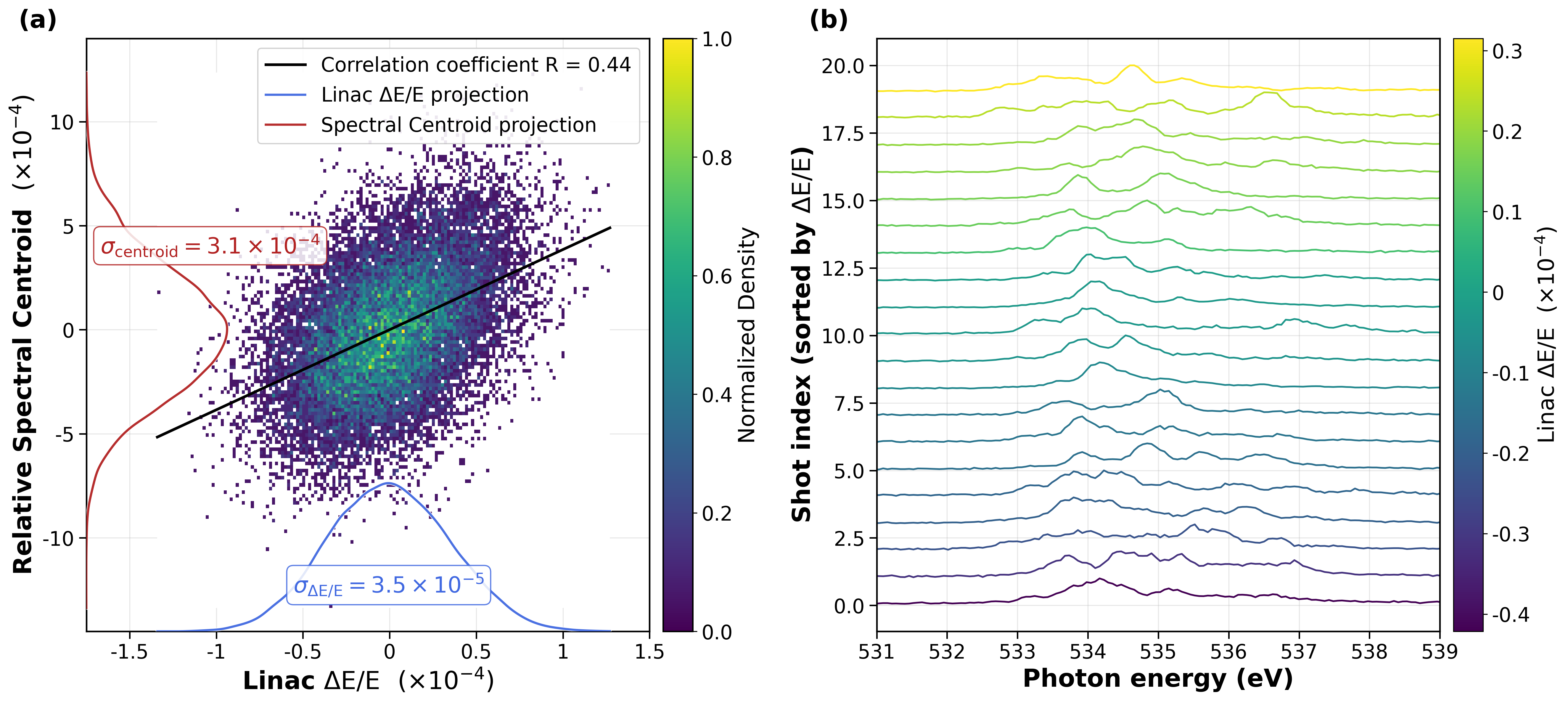}
    \caption{Analysis of a BSA dataset with 20,000 shots over 0.6 seconds at a 33~kHz beam rate. (a): The correlation between the X-ray spectral centroid offset and the linac beam energy. It shows the spectral centroid variation is mostly dominated by the SASE FEL fluctuations (see text with details). (b): Example of 20 consecutive X-ray spectral profiles sorted by the linac beam energy.}
    \label{fig:spectra}
\end{figure}

Analyzing a dataset of 20,000 consecutive shots including the X-ray spectra from beam-synchronized acquisition (BSA) provided information on how the electron beam energy jitter affected the X-ray photon energy variations. As shown in Fig.~\ref{fig:spectra}a, the measured linac energy r.m.s. jitter was $3.5 \times 10^{-5}$ over 0.6 seconds, and the correlation coefficient $R$ between the X-ray spectral centroid and the linac energy was 0.44. The square of the correlation indicates that the linac energy jitter accounted for only 19\% of the X-ray spectral centroid jitter variance. The r.m.s. bunch charge jitter in this BSA dataset was about 3\%, causing additional energy jitter growth from wakefield-induced energy loss in the downstream transport line, which accounted for another 14\% of the X-ray spectral centroid jitter variance (see Methods). Thus, removing the energy jitter correlation from the linac and downstream wakefields would decrease the spectral centroid jitter from $3.1\times 10^{-4}$ to $2.5\times 10^{-4}$. This demonstrates that at this energy jitter scale, X-ray photon energy stability has a weak correlation to the electron beam energy and charge, but is primarily dominated by the SASE FEL fluctuations and measurement noises. The SASE spectral fluctuation can also be seen from the 20 consecutive single-shot examples of the spectral profile in Fig.~\ref{fig:spectra}b.

\subsection*{Rate control and HXR/SXR multiplexing}
Another feature of the CW XFEL is the flexibility in pulse pattern and rate control. Since the accelerator RF fields are continuous, the bunch pattern is not tied to the RF pulse distribution but is determined entirely by the injector laser and the timing system while accounting for the RF cavity frequency constraints. The maximum beam rate was chosen as 200 cycles of the 185.7~MHz gun RF, equivalently 1400 cycles of the 1300~MHz linac RF, giving 928.571~kHz and a bunch spacing of 1.077~\si{\micro\s}~\cite{Krejcik2026}. With this scheme, users can select any intermediate rates by integer division of the full rate. For example, the typical operating rates of 93~kHz, 71~kHz, 66~kHz and 33~kHz correspond to the maximum rate divided by 10, 13, 14, and 28, respectively. Burst patterns can also be configured with pulses at rates up to the maximum and with a flexible selection of burst durations. This capability is particularly useful for experimental data acquisition using integrating X-ray detectors, and also for the calibration of average current and beam-loss monitoring devices. 

The timing pattern also enables multiplexing of electron beams to the two lines, with each undulator line independently served by a single linac without one affecting the other (see Methods). Simultaneous interleaved operation of the SXR and HXR undulator lines has been successfully demonstrated, with both beamlines operating at 16 kHz during a test in September 2025. The Hard X-ray performance during the test achieved FEL pulse energies of approximately 70~\si{\micro\J} at 2.5~keV, and 15~\si{\micro\J} at 3.5~keV. Optimization of the hard X-ray performance was limited by the machine time availability and user programmatic priorities, as the hard X-ray instruments require upgrades for high pulse rate operation planned during the 2026 downtime.%

\subsection*{X-ray user operation}

The LCLS-SC facility upgrades included three new experimental instruments: TMO (time-resolved molecular and optical science)~\cite{Walter:gb5129} for studying isolated quantum systems, chemRIXS for studying condensed phase chemical dynamics using resonant inelastic X-ray scattering (RIXS)~\cite{10.1063/5.0335462}, and qRIXS which is focused on momentum resolved RIXS measurements in quantum materials. 
ChemRIXS and qRIXS use the same monochromator and are housed in a single hutch referred to as RIX.
The three instruments, TMO, chemRIXS, and qRIXS underwent a full commissioning process using the continuous X-ray pulses from the superconducting XFEL. 
This was accompanied by the commissioning of new high-repetition rate laser~\cite{Windeler_2019}, controls, data acquisition, and analysis systems. Following a validation period and user-assisted early science experiments, these instruments welcomed external users and were employed to conduct experiments in the second half of 2024 and 2025. 

The orders-of-magnitude X-ray flux improvement provided by the LCLS-SC XFEL, combined with the newly built experimental instruments, has already enabled new opportunities, with higher efficiency, such as conducting statistical spectroscopy on quantum processes that were previously starved for photons, or understanding the excited-state energy and charge flow in complex molecular systems. For example, compared to the previously performed time-resolved
RIXS maps on the strong-field ionized water with 120-Hz pulse rate at the LCLS-NC, we were able to acquire a dataset with three times the statistics ($>1\times 10^{6}$ events) in 1/20th the time with X-rays of 8.3~kHz~\cite{10.1063/5.0335462}.

In addition to the initial SASE FEL operational mode, advanced modes are under development. 
One notable achievement is the production of sub-femtosecond pulses at high repetition rates~($>$10~kHz)~\cite{PhysRevLett.134.115001, XLEAP_LCLS2}, which are highly desirable by much of the TMO community. 
These pulses are produced via the XLEAP scheme, initially developed with LCLS-NC-based XFEL~\cite{duris2020tunable, Zhang_2020}.

\section*{Summary and energy upgrade}

In summary, the first continuous-wave superconducting linac-based XFEL has been commissioned at SLAC. Operation at a bunch rate of 93~kHz has been demonstrated and up to 71~kHz of soft X-ray pulses have been delievered to users. 

Based on the successful operation of the CW superconducting linac, an energy upgrade is underway to add 23 more cryomodules, aiming for a final electron beam energy of 8~GeV. Meanwhile, the SXR undulator line was modified to prepare for the energy upgrade, increasing the undulator period length from 39~mm to 56~mm, which enables coverage of the same soft X-ray photon energy range with an 8-GeV beam. 
The higher beam energy will nominally extend the HXR range to 12.8~keV~\cite{raubenheimer:fls18-mop1wa02}. The SXR and HXR FELs and beamlines will be recommissioned during the summer of 2027. User programs will resume with the soft X-ray instruments following the SXR beamline FEL recovery. HXR FEL commissioning is expected to proceed in parallel via the HXR/SXR multiplexing operation mode. 

\section*{Methods}
\subsection*{Injector}
Special designs have been considered for CW operation of the injector. The RF frequency of the VHF gun is significantly lower than that of conventional S-band ($\sim$3~GHz) guns used in pulsed normal-conducting accelerators, allowing for a larger cavity size---a critical design choice for managing the substantial heat load ($\sim$70~kW) from the continuous RF power. Mechanical tuners keep the gun cavity on frequency for small changes in the gun temperature~\cite{10.1063/1.4941836}. In the gun, UV laser pulses that impinge on a Cs$_2$Te photocathode generate bunches near the crest of the RF. The $\sim$700~keV bunches out of the gun are subsequently compressed by a factor of $\sim$3 to about 1~mm r.m.s.\ using a 2-cell 1.3-GHz normal-conducting buncher cavity. Full compression occurs while the bunches are accelerated in the first cryomodule.

During injector commissioning, a few modifications helped improve the beam performance. First, the cathode plug geometry was modified: a new plug extending 1~mm further into the gun cavity dramatically suppressed the dark current from $\sim$3~\si{\micro\A} down to the nano-ampere level~\cite{PhysRevAccelBeams.28.043401, Zhou_2026_injector}. Second, the injector beam energy was reduced to 75~MeV, allowing the cavities in the first cryomodule to operate at lower gradients to mitigate observed field emission~\cite{AlsbergSRF25}. Third, the laser heater, which was designed to control the beam's energy spread via laser-electron interaction in a short undulator~\cite{PhysRevSTAB.13.020703}, was changed to operate in a third-harmonic mode due to the reduced beam energy. With a 75~MeV beam and an adjusted heater undulator gap of 31~mm, the fundamental resonant wavelength was changed to 3~\si{\micro\m} while the laser wavelength remained at the original value of 1~\si{\micro\m}. Fourth, to suppress the beam halo, a configuration was developed that combined the buncher and the second cavity in the CM01 to compress the bunch~\cite{zhang2025beamhaloformationlongitudinaltransverse}.

\subsection*{Superconducting linac}
To support CW operation in the SC linac, each of the 296 cavities is powered by a dedicated 4-kW solid-state amplifier, a configuration with a single RF source per cavity, regulated by an FPGA-based LLRF system developed by Berkeley Lab~\cite{doolittle:srf17-frxba02}. This design offers operational efficiency and stability and also allows independent phase and amplitude control of each cavity. The dynamic heat load was reduced by an improvement in the cavity quality factor ($Q_0\sim3\times 10^{10}$), achieved via a nitrogen doping technique~\cite{gonnella2015nitrogen}. CW operation also shifts the primary technical challenges from managing pulsed RF transients to minimizing long-term drifts, mechanical vibration, and helium pressure induced cavity detuning (micophonics). The slow ($\gg1$s) r.m.s.\ cavity detuning variations from microphonics, typically 6\% of the cavity half bandwidth~\cite{PorterSRF23microphonics}, are readily compensated by cavity piezoelectric actuators with the LLRF system.

Reaching an energy of 4.3~GeV after L3B as planned for the high energy upgrade will require additional RF conditioning of the linac cavities, a process that systematically eliminates resonant electron multipacting~\cite{AlsbergSRF25}. A multipacting processing procedure was successfully tested in a subset of cavities, but was not performed on the entire linac, as 3.75~GeV was sufficient for the initial soft X-ray scientific programs. The planned replacement of two problematic cryomodules in L3B during the 2026 downtime should also help achieve higher linac energies. 

\subsection*{Bunch charge and energy jitter analysis}
The bunch charge jitter of the BSA data in Fig.~\ref{fig:spectra} was 3\%, twice the design tolerance. To investigate the source of the bunch charge jitter, fast Fourier transform analysis of the bunch charge in the BSA dataset revealed dominant narrow-band components at 1690~Hz and higher harmonics~\cite{Decker_2026FEL}. These components originate in the gun laser system; its scheduled replacement in 2026 should eliminate this issue in the future. Excluding these narrow-band components in the BSA data, the charge jitter reduces to 1.8\%, approaching the design specification of 1.5\%.

The bunch charge jitter causes additional energy jitter growth from resistive-wall wakefield effect in the post-linac transport line. As analyzed in Ref.~\cite{Zhang2026}, the resistive-wall wakefield gives a loss factor of $\sim$76~keV/pC through the $>$2~km beamline. Applying the loss factor in the data, it shows that the final r.m.s. energy jitter
at the undulator entrance will be about twice the linac exit value with the 3\% charge jitter, consistent with the modeling benchmark~\cite{Zhang2026}. Correlation analysis indicates that the total final energy jitter accounts for 33\% of the spectral centroid variance, still a small fraction compared to the dominant SASE fluctuations.

\subsection*{Timing pattern for multiplexing operation}
The timing pattern defines five beam destinations: the injector diagnostic line, the linac to A-line station~\cite{markiewicz2022slaclinacesalesa}, the beam switchyard dump, and the two undulator lines. Each destination carries an independent beam request at its own rate, interleaved or offset in time within the pattern. This is executed using two spreader kicker systems governed by the main timing system's destination control~\cite{mattison:IBIC2023}. A bunch designated for the SXR (or HXR) line triggers the corresponding kickers to deflect the beam to the intended destination. When one undulator line is switched to a lower rate, due to a beam fault or user request, the extra bunches are directed to the straight-ahead beam switchyard dump, maintaining constant beam loading in the SC linac. This approach helps stabilize linac operation.

\subsection*{Acknowledgments}
The LCLS-II project was led by the SLAC National Accelerator Laboratory and was developed and built in collaboration with Cornell University and four other DOE national laboratories: Argonne, Berkeley Lab, Fermilab, and Jefferson Lab. The authors express their sincere thanks to the many people at SLAC and the partner laboratories who contributed to this project, including the people from project management, accelerator design and modeling, cryogenic system, accelerator and X-ray controls, RF and electrical engineering, mechanical design, metrology, precision magnetic measurements, power conversion, safety system engineering, and the radiation physics. For their efforts during commissioning and operation, we are grateful for the dedicated support from the accelerator and LCLS operation teams, the machine and LCLS coordination teams, the TMO and RIXS instrument teams, and the facility maintenance groups. The authors also thank visiting scientists from DESY/EuXFEL and the partner labs for participating in the commissioning tasks. We are grateful for SLAC former employees P. Emma, J. Welch, S. Gilevich, G. Marcus, J. Duris and C. Mayes, who supported the system commissioning at the early stage, and the project leadership and management team, in particular the project directors J. Galayda, N. Holtkamp and G. Hays, who led the LCLS-II project at different stages. 
Upgrades and operation of the Linac Coherent Light Source~(LCLS) at SLAC National Accelerator Laboratory are supported by the U.S. Department of Energy, Office of Science, Office of Basic Energy Sciences under Contract No. DE-AC02-76SF00515.

\subsection*{Data availability}
All data in this study are available from the corresponding author upon reasonable request.

\subsection*{Author contributions}
All authors have contributed to the design, test, and commissioning of the LCLS-SC accelerator or X-ray systems. D.C., W.C., Y.D., J.Q., N.S., C.Z., and Z.Z. performed data analysis and modeling benchmark. Y.D. wrote the manuscript draft with input from C.A., J.C., G.D., A.S.F., Z.H, P.K., N.N. and D.Z.
\subsection*{Competing interests}
The authors declare no competing interests.

\bibliographystyle{naturemag}
\bibliography{accel.bib}

\end{document}